\documentclass[10pt,tikz,twocolumn,floatfix,showpacs]{revtex4-2}
\usepackage[utf8]{inputenc}
\usepackage{amsthm}
\usepackage{comment}
\usepackage[T1]{fontenc}    
\usepackage[british]{babel}  %Do hyphenation according to british english
\usepackage[sc,osf]{mathpazo}
\usepackage[scaled=0.86]{berasans}  % URL font that go well wtih palatino
\usepackage[colorlinks=true, citecolor=blue, urlcolor=blue, linkcolor=blue]{hyperref}  %Hyperlinks (pink, green, blue)
\usepackage{float}
\usepackage{graphicx} % Package to insert exteral figures
\usepackage{subfig}
\usepackage{bitset}
\usepackage[babel]{microtype}  %Improves text justification
\usepackage{tikz}
\usetikzlibrary{arrows.meta, positioning,shapes,calc}
\usepackage{amsmath,amssymb,bm,amsfonts,mathrsfs,bbm} %Useful math packages
\usepackage{xspace}  %Useful to add space in macros
\usepackage{pgfplots}
\usepackage{xcolor,colortbl}
\def\ba{\begin{equation}}
	\def\ea{\end{equation}}
\def\bea{\begin{eqnarray}}
	\def\eea{\end{eqnarray}}
\def\ben{\begin{equation*}}
	\def\een{\end{equation*}}
\def\bean{\begin{eqnarray*}}
	\def\eean{\end{eqnarray*}}
\def\bma{\begin{mathletters}}
	\def\ema{\end{mathletters}}
\def\bi{\begin{itemize}}
	\def\ei{\end{itemize}}

\newcommand{\be}{\begin{equation}}
	\newcommand{\ee}{\end{equation}}

\newcommand{\kommentar}[1]{}

\newcommand{\forget}[1]{}

\newtheorem{theorem}{Theorem}

\begin{document}
	
	\title{Partial Entanglement Swapping Network}
	%\title{$n$$-$$1$ Fractional $e$bits Assisted With $n$ $c$bits Suffice For Creating $n$-partite Genuine Entanglement Across Quantum Network}
	%#####################################
	\author{Kaushiki Mukherjee}
	\email{kaushiki.wbes@gmail.com}
	\affiliation{Department of Mathematics, Jhargram Raj College, Jhargram, West Bengal 721507, India}
	
	%########################################
	\begin{abstract}
		Over years entanglement swapping network(ESN) along with its several modified versions are designed to distribute entanglement over multi-party quantum networks. Some of those can even create tripartite genuine nonlocal resource starting from three tripartite   bipartite nonlocal states and using more than two bits of classical communication. Present work points out the possibility of creating certifiable tripartite genuine entanglement by utilizing only two partially entangled bipartite states and single $c$bit. For that a tripartite framework of stochastic sequential measurements is introduced. The network can generate certifiable(via Svetlichny inequality violation) tripartite genuine entanglement shared among all the distant observers starting from two bipartite entangled states assisted with one bit of classical communication($c$bit). Similar to any ESN, the framework can create correlations between distant parties some of which do not share any direct common past. However, it requires lesser number of $c$bits compared to existing ESNs. Also, here all the distant observers share genuine correlations at the end of the sequence of measurements, in contrast to any ESN where only a proper subset of all the observers remain correlated after the completion of the entire sequence. Sufficient examples($4$ and $5$-partite genuine nonlocality) are provided to point out the possibility of generalizing the framework for the task of generating $n$-partite genuine nonlocality utilizing $n$$-$$1$ bipartite entangled states assisted with $n$$-$$2$ $c$bits.
		%Over years entanglement swapping network along with its several modified versions are designed to distribute entanglement over multi-party quantum networks. As reported in .., some of those can even create tripartite genuine nonlocal resource starting from three  tripartite non-genuinely nonlocal states and using more than two bits of classical communication. Present work claims the possibility of creating certifiable $n$-partite genuine entanglement   introduces a tripartite framework of sequential measurements that can create certifiable tripartite genuine entanglement shared among all the distant observers utilizing only two 
		\end{abstract}
	\date{\today}
	%\pacs{03.65.Ud, 02.50.Le, 03.67.Ac}
	%\pacs{03.65.Ud, 03.67.Mn}
	\maketitle
	Long range distribution of entanglement constitutes a necessary component of multi-party quantum information processing tasks. In past such distribution relied only upon point-to-point communication of entangled particles through noisy channels. Owing to environmental noise, such methods of direct long-distance distribution resulted in exponential decay of entanglement fidelity. Use of quantum repeater networks can significantly mitigate such problem by substantially reducing entanglement degradation\cite{qr1,qr2,qr3,qr4,qr5}. In recent times, experimental developments\cite{exp1,exp2} clubbed with significant advancement of quantum technology has opened the possibility of practically implementing intermediate-scale quantum networks\cite{scale}. In any such network several distant nodes become correlated by sharing bipartite or multipartite(as per the network's topology) entanglement. Consequently, quantum repeater networks become useful in different information processing tasks such as  conference key agreement\cite{cka,b15,b16,b17}, quantum secret sharing\cite{all,b14}, distributed quantum computation\cite{b19}.
	\par Entanglement swapping network(ESN) constitutes the core ingredient of any quantum repeater network. In \cite{zuk1}, the authors introduced ESN. Since its inception, study of such quantum protocols underwent multifaceted exploration from both theoretical\cite{exp3,zuk2,bose,aditi,ens1,grd1,grd2,bp,km3} and experimental perspectives\cite{exp2,exp4}. Being sequential in nature, measurement contexts involved in any ESN belong to the class of SLOCC(Stochastic Local Operations with Classical Communication\cite{entg}). 
	\par To explain further, consider the simplest ESN involving two quantum sources $\mathcal{S}_1,\mathcal{S}_2,$(say), each generating a singlet state(often referred to as an $e$bit),  and three parties(referred to as \textit{nodes}) $A,B,C$(say). While $B$ shares and $e$bit with each of $A$ and $C,$ the pair $(A,C)$ is initially uncorrelated. Central node $B$ first performs suitable joint measurement, Bell basis measurement(BSM\cite{zuk1}) for instance, on the two qubits that it receives from $\mathcal{S}_1,\mathcal{S}_2.$ Based on one of the four possible outputs of BSM, $B$ broadcasts two classical bits($c$bits) to $A$ and $C.$ Based on that $A,C$ now share a bipartite conditional state($\rho_{\small{cond}},$say). Finally, entanglement between $A,C$ is certified based on Bell-CHSH violation by correlations arising from $A,C^{'}$s suitable local measurements on their respective share of qubit constituting $\rho_{\small{cond}}.$
\par Over years, basic structure of ESN has been generalized in multiple directions. In \cite{zuk2} the authors designed ESN generating tripartite genuine entanglement among initially uncorrelated nodes. Further generalization was provided in \cite{bose} where ESN generating multipartite GHZ state was designed. Extensive study of multipartite ESN involving different types of resources such as entanglement\cite{exp1,exp2,exp3,exp4}, Bell nonlocality\cite{aditi,bp}, steering nonlocality\cite{km3}, nonlocal boxes\cite{ens1} has been made since then. Some of these studies focused on employing ESN not only to correlate initially uncorrelated distant parties but also to point out its utility to create stronger quantum resource consuming comparatively weaker resource\cite{aditi,grd1,grd2,bp,km3} by suitably designing the network topology and choosing proper measurement contexts assisted with classical communication. Present study will be contributory in this direction.\\
	%Apart from its use in quantum repeaters for distributing long range entanglement, ESN also facilitates Basic functionality of any ESN is to create entanglement among two or more distant observers sharing no direct common past. 
\textit{Partial Swapping Scheme:} As is clear from the term \textit{entanglement swapping}, basic functionality of any ESN, say for instance an ESN involving three parties $A,B,C,$ is to transfer entanglement from two independent pairs $(A,B), (B,C)$ of entangled particles to another pair of initially uncorrelated particles $(A,C)$. At the end, $B$ becomes uncorrelated with both $A$ and $C.$ To this point, one may be curious enough to think \textit{of any possible alteration of the tripartite ESN so that all the parties share entanglement at the end of the sequence of measurements.} Present work proposes a relevant modification of the SLOCC scenario involved in ESN. Altered network structure will be such that for suitable bipartite entangled states shared within each pair $(A,B)$ and$(B,C)$ and suitable measurement choices, $A,B,C$ will finally share genuine entanglement. Unlike ESN, complete swapping of entanglement will not occur in the proposed modification. Precisely, entanglement from two initially uncorrelated pairs will not be swapped completely to entanglement between two parties that do not share any direct common past initially. Instead, entanglement of two bipartite states($\rho_1,\rho_2,$say) will get suitably realigned so that the overall entanglement in the network will finally settle down as genuine tripartite entanglement shared by $A,B,C$. Such a SLOCC set-up may thus be perceived of swapping entanglement \textit{partially} across the entire network. Involved sequential measurement scenario will thus be referred to as \textit{partial swapping scheme} and corresponding network of three parties as tripartite \textit{partial entanglement swapping network(PSN)} or simply \textit{partial swapping network(PSN).} Partial swapping scheme will also be applicable to network involving more than three parties to design a generalized partial swapping network creating $n$ partite genuine entanglement for any finite $n$$>$$3.$
% Speaking of generating genuine tripartite entanglement or genuine nonlocal correlations among uncorrelated distant nodes, existing ESNs vary in the resources used. For this purpose, some ESNs use tripartite genuinely entangled states\cite{bose,bp,exp1,exp3}. Some ESNs can even generate genuine entanglement starting from lesser resource of bipartite entanglement\cite{aditi}. 
\par Till date, to the best of author's knowledge, any existing ESN creating tripartite genuine entanglement starting from bipartite entanglement require three bipartite entangled states along with no less than three $c$bits of communication\cite{bose,bp,exp1,exp3,aditi}. In this context it becomes relevant to inquire whether \textit{requirement of resources, both in terms of quantum entanglement and classical communication, can be lowered to create tripartite genuine entanglement among parties all of which do not share direct common past?} Using tripartite partial swapping network(PSN) this query will be addressed in affirmative. Precisely, PSN will be capable of creating tripartite genuine entangled state starting from two bipartite entangled states and requiring a single bit of communication. Before formally introducing such network, let the basic idea underlying such design be illustrated with a simple example. 
\par
\begin{center}
		\begin{figure}
			\includegraphics[width=2.4in]{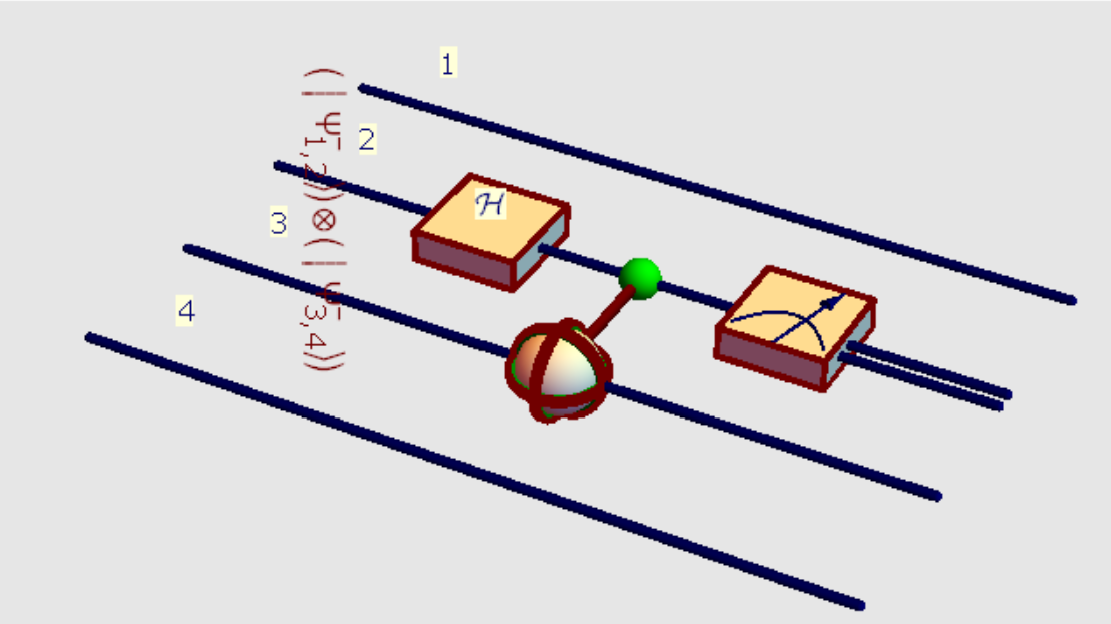}\\
			\caption{\emph{Tripartite GHZ state created from 2 $e$bits and 1 $c$bit.}}
			\label{fg1}
		\end{figure}
	\end{center}

 Consider two copies of singlet states:$|\psi^{-}_{1,2}\rangle,|\psi^{-}_{3,4}\rangle$ shared between two pair of parties $(A,B)$ and $(B,C)$ respectively. Let $B$ first apply Hadamard gate on $2^{nd}$ qubit of $|\psi^{-}_{1,2}\rangle$ followed by controlled NOT gate on $1^{st}$ qubit of $|\psi^{-}_{3,4}\rangle$ with $2^{nd}$ qubit of $(\mathbb{I}_2\otimes\mathcal{H})|\psi^{-}_{1,2}\rangle$ as the controlled qubit(see Fig.\ref{fg1}). Let $|\chi_{1,2,3,4}\rangle$ denote the overall state vector shared between $A,B,C$. Next, let $B,$ holding  $2^{nd},$ $3^{rd}$ qubits of $|\chi_{1,2,3,4}\rangle,$ measure $2^{nd}$ qubit in $X$ basis and broadcast $1$ $c$bit corresponding to its measurement output. Depending on the bit value $i$
	$A,B,C$ finally share a conditional state $\xi^{(i)}(i$$=$$0,1)$ which is a GHZ state for both $i$$=$$0,1$(see supplementary material for details). For verifying genuine entanglement in a device-independent manner, the parties can perform suitable local measurements on their respective share of $\xi^{(i)}$ to test Svetlichny inequality's violation\cite{svet}. 
	\par Above illustration clearly points out the possibility of generating tripartite genuine entanglement starting from only two bipartite entangled states. In contrast to any SLOCC framework attached with existing ESNs, here the sequential measurement scenario requires only one bit of communication. Also, finally all the parties($A,B,C$) share correlation unlike the usual scenario in any ESN where at the final stage only the two initially uncorrelated parties($A,C$) get correlated but the central one($B$) does not share any correlation with $A$ or $C.$ Such a framework may thus turn out to be useful in information-processing tasks such conference-key agreement\cite{b15,b16,b17}, all parties quantum secret sharing\cite{b14}, etc in which all the observers need to collaborate together and hence need to share correlation. 
	\par
\begin{center}
		\begin{figure}
			\includegraphics[width=1.8in]{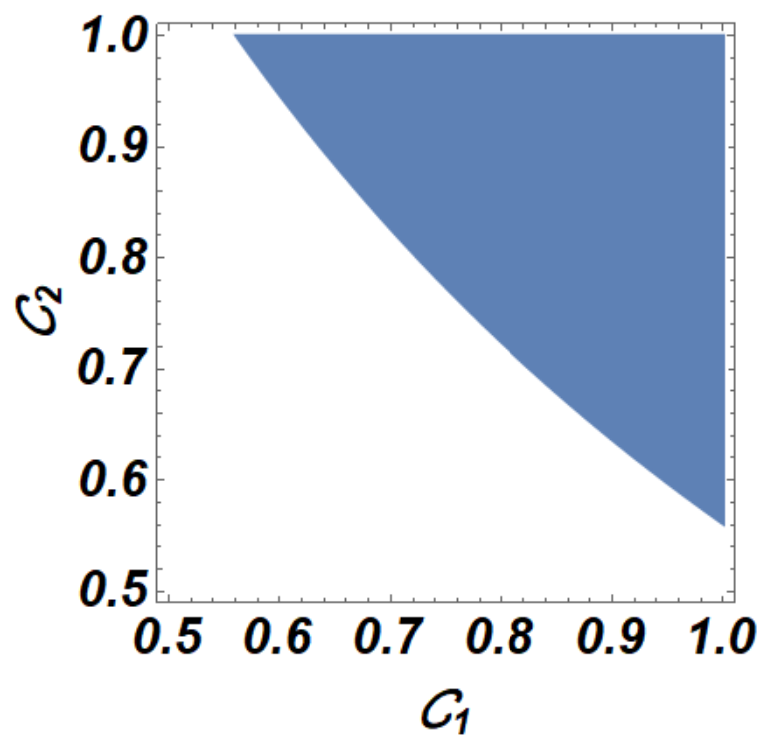}\\
			\caption{\emph{Shaded region gives restricted range of concurrence of $\rho(v_1),\rho(v_2)$ for which tripartite genuine nonlocality is detected for both conditional states $\varrho^{(0)},\varrho^{(1)}$ resulting in $4^{th}$ step of $\mathcal{P}_{\mathcal{N}}^{(3)}$.}}
			\label{fg2}
		\end{figure}
	\end{center}

 In above example two maximally entangled states are used as resource. One may now inquire whether \textit{tripartite genuine entanglement be created using two non maximally entangled states and one $c$bit of communication?} Also, \textit{can any such SLOCC based measurement context be generalized to create $n$-partite genuine entanglement with $n$$\geq$$4$?} To address these queries, a $n$-partite partial swapping network is designed next. Henceforth $\mathcal{P}_{\mathcal{N}}^{(n)}$ will denote a partial swapping network.
		\begin{center}
	\begin{figure}
		\includegraphics[width=3.4in]{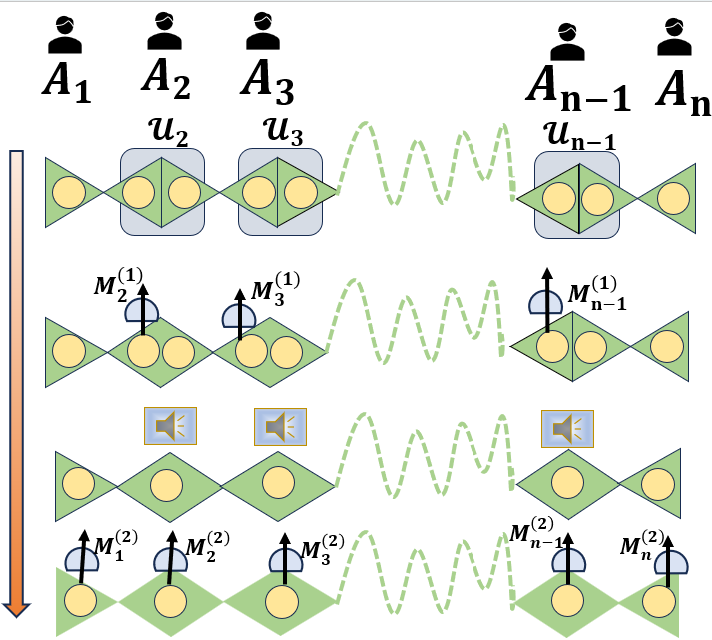}\\
		\caption{\emph{Schematic representation of $\mathcal{P}^{(n)}_{\mathcal{N}}$.}}
		\label{fg0}
	\end{figure}
\end{center}
	 %Also for further discussion any two-qubit pure entangled state with concurrence $\mathcal{C}$$<$$1$ will be referred to as one \textit{fractional $e$bit.} Such a terminology is justified in the context of resource theory where a two-qubit maximally entangled state($\mathcal{C}$$=$$1$) is referred to as one $e$bit\cite{wilde}.\\
	\textit{Partial Swapping Network($\mathcal{P}_{\mathcal{N}}^{(n)}$):} Consider a linear $n$-partite network($\mathcal{N}_{n}$) involving $n$$-$$1$ quantum sources $\mathcal{S}_1,\cdots,\mathcal{S}_{n-1}$ and $n$ distant observers(nodes) $A_1,\cdots,A_{n}$(see Fig.\ref{fg2}). $\forall i,$ $\mathcal{S}_i$ distributes a two-qubit bipartite entangled state $\rho_i$ between the pair $(A_i,A_{i+1}).$ Initial overall state in $\mathcal{N}_{n}$ is of the form $\varrho_{\small{in}}$$=$$\otimes_{i=1}^{n-1}\rho_i$. Each of $n$$-$$2$ nodes $A_2,\cdots,A_{n-1}$, receiving two qubits, will be referred to as \textit{central node} whereas $A_1,A_n,$ each receiving single qubit,will be called \textit{extreme nodes.} Entire SLOCC framework associated with this network may be divided into following steps:
	\begin{enumerate}
		\item [(i)] $\forall i$$=$$2,\cdots,n$$-$$1,A_i$ applies two-qubit unitary operations $U_i$(say) on the joint state of the two qubits received from $\mathcal{S}_{i-1},\mathcal{S}_i.$ $\varrho_{\small{in}}$ gets transformed to $\varrho^{'}$$=$$\mathbb{I}_2\otimes_{i=1}^{n-1}U_i\otimes\mathbf{I}_2\cdot\varrho_{\small{in}}\cdot\mathbb{I}_2\otimes_{i=1}^{n-1}U_i^{\dagger}\otimes\mathbb{I}_2.$ 
		\item [(ii)] $\forall i$$=$$2,\cdots,n$$-$$1,$$A_i$ performs projective measurement($M_i$) on one of the two qubits in its possession.
		\item [(iii)] $\forall i$$=$$2,\cdots,n$$-$$1,$ $A_i$ broadcasts one $c$bit to convey its measurement output($o_i$$\in$$\{0,1\})$ to the other nodes. So in total $n$$-$$1$ $c$bits are broadcast across $\mathcal{N}_n.$ Depending on the output $(o_2,\cdots,o_{n-1}),$ $A_1,A_2,\cdots,A_n$ now share one of $2^{n-1}$ possible conditional $n$ qubit states $\varrho^{(o_2,\cdots,o_{n-1})}$ with probability $P_{o_2,\cdots,o_{n-1}}$$=$$\textmd{Tr}[\otimes_{i=2}^{n-1}M_i\cdot\varrho^{'}].$  \\
		\item [(iv)]The parties next adopt anyone of the following two strategies:
		\begin{itemize}
			\item  $\varrho^{(o_2,\cdots,o_{n-1})}$ is subjected to full state tomography in order to compute  some genuine entanglement measure.
			\item $\forall i$$=$$1,\cdots,n,$ $A_i$ performs local measurement by choosing randomly from a set($S_i$) of two projective measurements: $S_i$$=$$\{\vec{n}_{i,1}.\vec{\sigma},\vec{n}_{i,2}.\vec{\sigma}|\vec{n}_{i,1},\vec{n}_{i,2}\in \mathbb{R}^3\}.$ Resulting $n$-partite correlations are used to test Svetlichny inequality\cite{svet}. 
		\end{itemize}
	\end{enumerate}
For at least one possible $(o_2,\cdots,o_{n-1}),$ if $\varrho^{(o_2,\cdots,o_{n-1})}$ violates Svetlichny inequality or some non zero value of any genuine entanglement measure is observed, then $\mathcal{P}_{\mathcal{N}}^{(n)}$ is said to be \textit{successful stochastically} with probability $P_{o_2,\cdots,o_{n-1}}$ in generating $n$-partite genuine entanglement. However, if genuine entanglement is verified(by anyone of the two strategies) for every possible $(o_2,\cdots,o_{n-1}),$  $\varrho^{(o_2,\cdots,o_{n-1})}$, then $\mathcal{P}_{\mathcal{N}}^{(n)}$ is said to be \textit{successful deterministically}.
	\par For a linear network of three parties($\mathcal{N}_3$) involving sources distributing any pure entangled states, above protocol turns out to be successful deterministically. Precisely, the following result holds.
	\begin{theorem}\label{thes1}
		For arbitrary pure two-qubit entangled states distributed by $\mathcal{S}_1$ and $\mathcal{S}_2$ in $\mathcal{N}_3,$ $\mathcal{P}_{\mathcal{N}}^{(3)}$ can generate tripartite genuine entanglement.
	\end{theorem}
	\textit{Proof:}See supplementary material.\\
	By theorem.\ref{thes1}, tripartite genuine entanglement can be obtained starting from pure non-maximally entangled bipartite states. This in turn justifies the claim that any two bipartite pure entangled states assisted with one $c$bit of communication suffice to create genuine entanglement across $\mathcal{N}_3.$ Also, concurrence($\mathcal{C}_1,\mathcal{C}_2$) of two arbitrary bipartite pure entangled states, used in $\mathcal{P}_{\mathcal{N}}^{(3)},$ get related with the tangle($\tau^{(i)}$) of any of the two possible pure tripartite states($\rho^{(i)}$) generated from $\mathcal{P}_{\mathcal{N}}^{(3)}$(see proof of theorem.\ref{thes1}):
	\begin{eqnarray}\label{ta}
		\tau^{(i)}&=&(\mathcal{C}_1\mathcal{C}_2)^2,\,\, i=0,1.
	\end{eqnarray}
%	Eq.(\ref{ta})indicates that for any non-zero value of $\forall\mathcal{C}_1,\mathcal{C}$$>$$0,$ genuine entanglement is obtained deterministically.
	\par Now, due to inevitable environmental interaction, in practical situations noisy entangled states get distributed across any network. It thus becomes pertinent to exploit the efficiency of $\mathcal{P}_{\mathcal{N}}^{(3)}$ while using mixed entangled states. \\
	\textit{Noisy Qubit Communication:}$\forall i$$=$$1,2,$ let both qubits of maximally entangled state(from $\mathcal{S}_i$) be sent across independent
	and identical single-qubit depolarizing channels $\mathbf{N}(\sqrt{v_i})$(say) characterized by noise parameter $v_i.$ $\forall i$$=$$1,2,$ $(A_i,A_{i+1})$ thus share a two-qubit Werner state $\rho(v_i)$:
	\begin{eqnarray}\label{wer}
		\rho(v_i)&=&\frac{v_i}{2}(|01\rangle-|10\rangle)\cdot(\langle 01|-\langle 10|)+\frac{1-v_i}{4}\mathbb{I}_{4}
	\end{eqnarray}
	$\forall v_i$$\in$$(0,1),$ $\rho(v_i)$ has concurrence $\mathcal{C}_i$$=$$\frac{-1+3v_i}{4}.$ For suitable choice of unitary operations and measurement settings, violation of Svetlichny inequality is observed deterministically(see supplementary material) if:
	\begin{eqnarray}\label{wer0}
		\Pi_{i=1}^2(1+2\mathcal{C}_i)&>&\frac{9}{\sqrt{2}}
	\end{eqnarray}
$\mathcal{P}_{\mathcal{N}}^{(3)}$ thus succeeds deterministically for some restricted range of $\mathcal{C}_1,\mathcal{C}_2$(see Fig.\ref{fg2}).
	\par
\begin{center}
		\begin{figure}
			\includegraphics[width=2in]{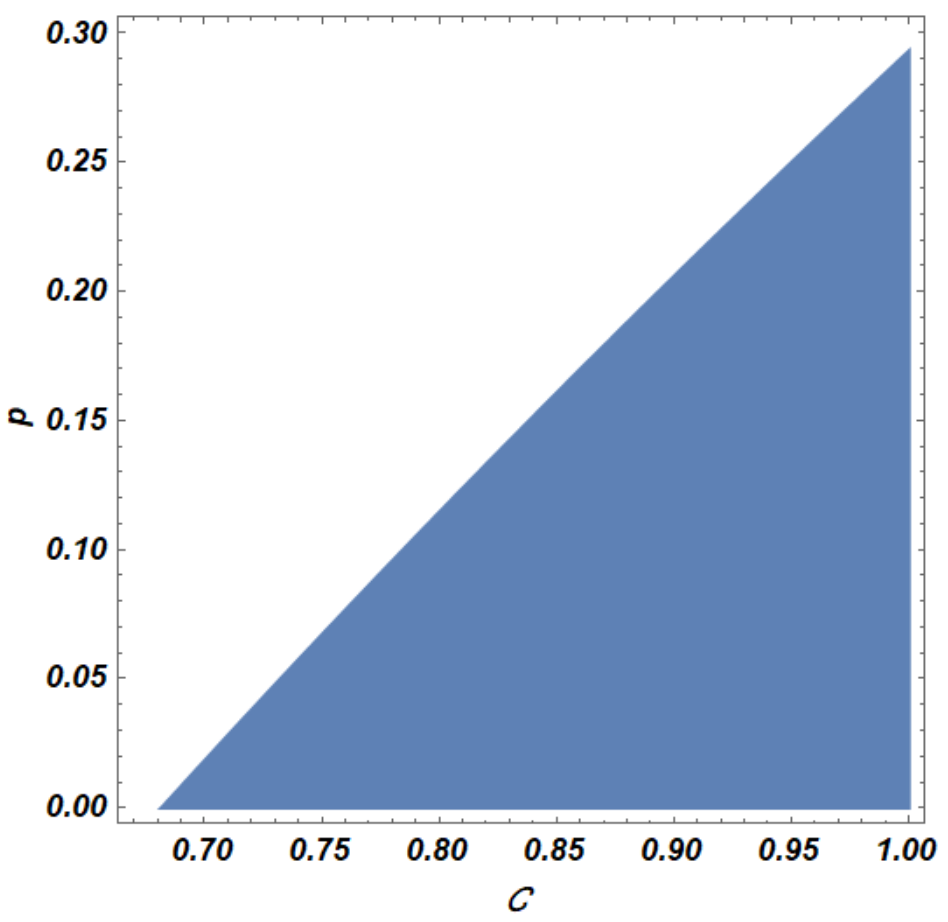}\\
			\caption{\emph{Shaded region gives concurrence $\mathcal{C}$ and noise parameter $p$ of $\rho_1(\alpha),\rho_2(\alpha)$ for which tripartite genuine nonlocality is detected deterministically in last step of $\mathcal{P}_{\mathcal{N}}^{(3)}$.}}
			\label{fg3}
		\end{figure}
	\end{center}

 Werner states belong to the family of maximally mixed marginal states characterized by absence of local Bloch vectors in Bloch sphere representation. $\mathcal{P}_{\mathcal{N}}^{(3)}$ may also be executed successfully if entangled states not having maximally mixed marginals are used. For instance, let $\rho_i(i$$=$$1,2$) used in $\mathcal{N}_3$ be the following subclass of $X$ states\cite{grd1}:
	\begin{eqnarray}\label{grd}
		\rho_i(\alpha)&=&(1-p)|\psi(\alpha)\rangle\langle\psi(\alpha)|+p |i_{\oplus 2}1\rangle\langle i_{\oplus 2}1|,\textmd{ \small{with }}\nonumber\\
		|\psi(\alpha)\rangle&=& \sin(\alpha) |01\rangle+\cos(\alpha) |10\rangle,\,\alpha\in[0,\frac{\pi}{4}];\, p\in[0,1];\nonumber\\
	\end{eqnarray}
	This subclass of $X$ states was used in several nonlocality activation based exploration\cite{grd1,grd2}. Concurrence of both $\rho_1(\alpha),\rho_2(\alpha)$ is given by $\mathcal{C}$$=$$(1-p)\sin(2\alpha).$ Members from this family(Eq.(\ref{grd})) can be used as initial states in designing successful $\mathcal{P}_{\mathcal{N}}^{(3)}$(see Fig.\ref{fg3}) if:
	\begin{eqnarray}
	(1+\mathcal{C})(1+\mathcal{C}-2p)&>&2\sqrt{2}.
	\end{eqnarray}
	\textit{Imperfect Measurements:} In last step of $\mathcal{P}_{\mathcal{N}}^{(3)},$ genuine entanglement detection may depend upon violation of Svetlichny inequality by measurement correlations obtained from $\varrho^{(o_1,\cdots,o_n)}$. Now practical implementation of measurement set-ups usually  differ from theoretical prescriptions. This in turn may result in different forms of imperfections in measurement settings. For instance measurements may have reduced sharpness. So instead of projective measurement $\vec{m}\cdot\vec{\sigma}$ in arbitrary direction $\vec{m},$ one must consider $\nu\vec{m}\cdot\vec{\sigma}$ with $\nu$ acting as the sharpness parameter. Again sometimes detectors may fail to detect events properly. For instance, a detector may fail to click corresponding to any of the two outputs($+$$1,-$$1$) for a single qubit projective measurement. This results in three possible outputs $\{+1,-1,\phi\}$ with $\phi$ denoting `\textit{no-click events}'. Discarding $\phi$ leads to detection loophole in testing Svetlichny inequality. To overcome this issue one may intercept a `no-click' event as one of the two possible outputs of perfect measurement, say $+$$1.$ Considering $\nu$ as sharpness parameter and $\mu$ as probability with which the detector detects an output, the imperfect setting($M(\mu,\nu)$) corresponding to $\vec{m}\cdot\vec{\sigma}$ takes the form:
	\begin{eqnarray}\label{imperfect}
		M(\mu,\nu)&=&\mu\nu\vec{m}\cdot\vec{\sigma}+(1-\mu)\sigma_0.
	\end{eqnarray}
	If above type of imperfect single-qubit projective measurements(Eq.(\ref{imperfect})) be considered in $\mathcal{P}_{\mathcal{N}},$ then possibility of detecting genuine entanglement reduces. 
	\par
\begin{center}
		\begin{figure}
			\includegraphics[width=2in]{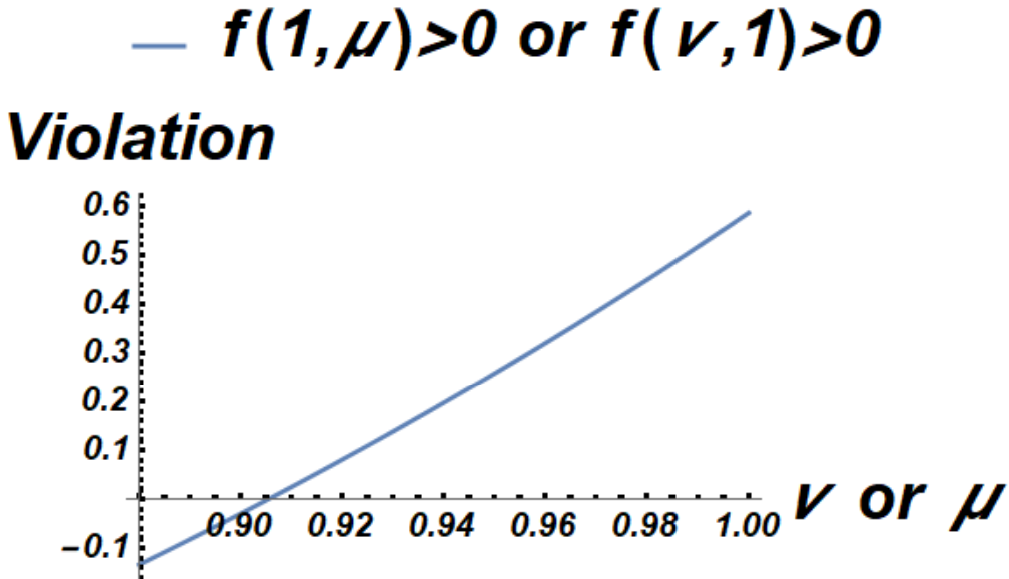}\\
			\caption{\emph{Plotting the range of sharpness parameter(for $\mu$$=$$1$) or detection efficiency(for $\nu$$=$$1$) of imperfect settings(Eq.(\ref{imperfect})) implemented in $2^{nd}$ and $4^{th}$ steps of $\mathcal{P}_{\mathcal{N}}^{(3)}$ for which $\mathcal{P}_{\mathcal{N}}^{(3)}$ succeeds deterministically. Here vertical axis represents violation of tripartite Svetlichny inequality.}}
			\label{fg4}
		\end{figure}
	\end{center}

\begin{center}
	\begin{figure}
		\includegraphics[width=2in]{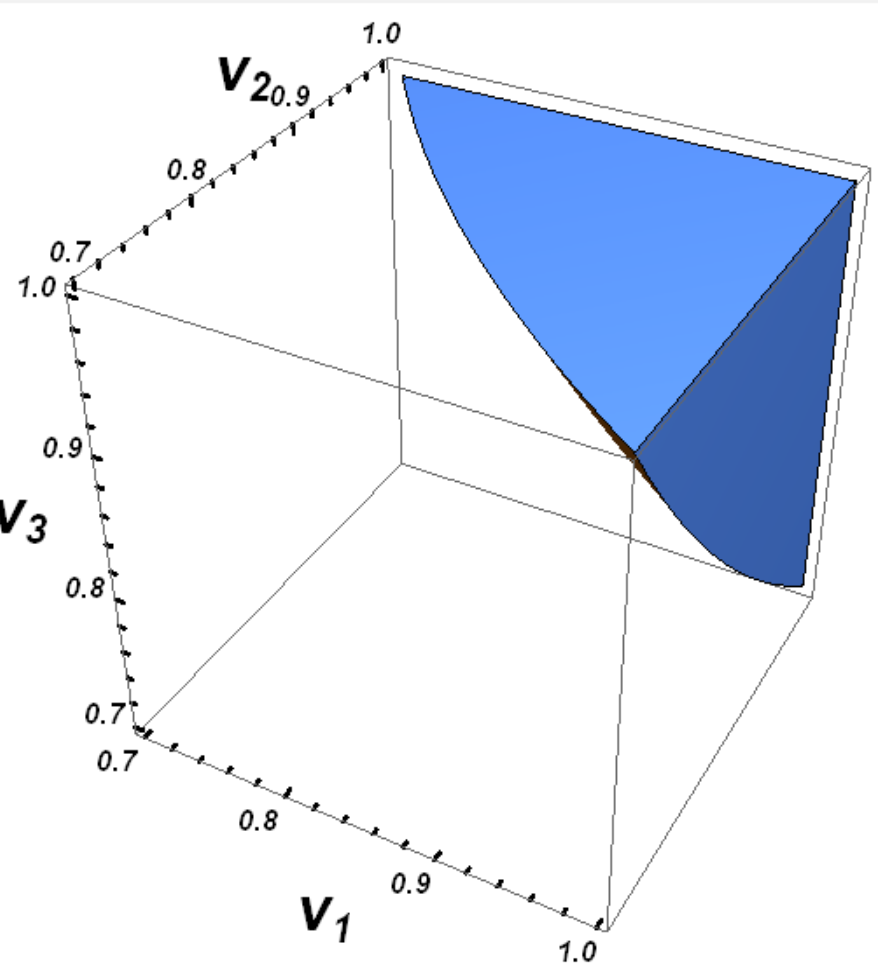}\\
		\caption{\emph{Plotting range of noise parameters($v_i$) of $\rho(v_i)(i$$=$$1,2,3$) used in $\mathcal{P}_{\mathcal{N}}^{(4)}$ and in $\mathcal{P}_{\mathcal{N}}^{(5)}$ with $\rho(v_4$$=$$1)$ for which genuine entanglement is generated across all the parties in the network.}}
		\label{fg5}
	\end{figure}
\end{center}

 To illustrate further the combined effect of unsharpness and detection loss of measurement settings, consider $\mathcal{N}_3$ where $S_1,S_2$ both distribute a singlet state. Let arbitrary single-qubit projective measurements involved in $2^{nd}$ and $4^{th}$ steps(relying on test of Svetlichny inequality) be noisy(Eq.(\ref{imperfect})). Even after implementing imperfect measurements, violation of Svetlichny inequality can be observed over some restricted range of $\mu,\nu.$ For instance, under some specific choice of settings(See supplementary material for details), Svetlichny inequality violation is observed deterministically if following relation holds:
	\begin{eqnarray}\label{imsvet}
		f(\mu,\nu)&=&(\nu\mu)^3 (1 + \nu\mu)-\sqrt{2}>0.
	\end{eqnarray}
	Eq.(\ref{imsvet}) points out that for sharp settings($\nu$$=$$1$), here detection efficiency of $\mathcal{P}_{\mathcal{N}}^{(3)}$ turns out to be approximately $91\%$(see Fig.\ref{fg4}). Again if the detectors are perfect then $\mathcal{P}_{\mathcal{N}}^{(3)}$ detects genuine entanglement if sharpness of the settings exceeds $0.91.$
\textit{Illustration Of $\mathcal{P}_{\mathcal{N}}^{(n)}$ For $n$$\geq$$4$:} $\mathcal{P}_{\mathcal{N}}^{(n)}$ can be used to generate genuine entanglement among more than $3$ distant observers. For instance consider $\mathcal{N}_n$ for $n$$=$$4,5$ where $\mathcal{S}_i$ generate entangled Werner state $\rho(v_i)(i$$=1,\cdots,n$$-$$1).$ For suitable choice of unitaries and measurements, $n$-partite Svetlichny inequality's violation is observed deterministically in $\mathcal{P}_{\mathcal{N}}^{(n)}$ if:
\begin{eqnarray}
	\Pi_{i=1}^n v_i>\frac{1}{\sqrt{2}},\,\,n=4,5.
\end{eqnarray}
So for both $n$$=4,5,$ $\mathcal{P}_{\mathcal{N}}^{(n)}$ succeeds in generating $n$-partite genuine entanglement(see Fig.\ref{fg5}). Such observation leads to following conjecture:\\
\textbf{\textit{Conjecture:}}\textit{
For any finite $n$$\geq$$4$, $\mathcal{P}_{\mathcal{N}}^{(n)}$ can be used to generate $n$-partite genuine entanglement using suitable $n$$-$$1$ two-qubit entangled states and $n$$-$$2$ $c$bits of classical communication.}
\textit{Application:} A $n$-partite conference key agreement(CKA) protocol generates a common secret key that is shared by all the distant observers\cite{cka}. Generation of the key relies upon the genuine network correlations shared among all the parties. All the parties need to collaborate jointly for successful execution of CKA protocol. 
As all the parties become genuinely correlated in  $\mathcal{P}_{\mathcal{N}}^{(n)},$ it may be used to design a CKA protocol. Precisely, it may be used to prepare and distribute several copies of a genuine entangled state($\varrho_{\small{G.E}},$say) across all the trusted parties. The parties then perform local measurements on their respective shares and classically communicate their outputs(as per some pre-fixed strategies) for different stages such as security checking, parameter estimation, sifted key generation rounds followed by error reconciliation to obtain the final secret key. 
\par  In a $(n,t)$ threshold quantum secret sharing with classical reconstruction(QSS-CR) protocol\cite{all}, a referee distributes shares of his secret(quantum state unknown to the players) to $n$ trusted parties(players). To recover the secret any subset of $t$ or more players need to collaborate using their shares. So, in $(n,n)$ QSS-CR protocol, all the players need to co-operate and hence share genuine correlations. So, here also $\mathcal{P}_{\mathcal{N}}^{(n)}$ may find direct application. For instance a referee may be distributing $n$$-$$1$ two-qubit entangled states $\rho_i(i$$=$$1,\cdots,n$$-$$1$), one in between each pair $(A_i,A_{i+1})$ of players. After execution of partial swapping scheme, all the players will share genuine entangled state($\varrho_{\small{G.E}}).$ Using $\varrho_{\small{G.E}},$ $A_1,\cdots,A_n$ may then collaborate(adopting some preset strategies) together to reveal the unknown quantum information. \\
\textit{Discussions:} Due to its ability to genuinely correlate all the observers in a linear network, $\mathcal{P}_{\mathcal{N}}^{(n)}$ may be useful in different information processing tasks that rely upon co-operation of all the trusted parties. However, proper designing of any such protocol needs detailed investigation. Precisely, introducing $\mathcal{P}_{\mathcal{N}}^{(n)}$ based information processing tasks warrants future systematic analysis from both theoretical and experimental perspectives.
\par A closer look at the SLOCC scenario involved in $\mathcal{P}_{\mathcal{N}}^{(n)}$ reflects the pragmatic role of two-qubit unitaries in correlating two uncorrelated pairs of bipartite entanglement. While present work only points out possibilities of successful execution of $\mathcal{P}_{\mathcal{N}}^{(n)},$ it is needless to say the success is heavily dependent on the choice of unitaries by the central nodes. In this context, characterization of the unitaries demands detailed investigation. Also, it will be interesting to establish relation in between bipartite entanglement content(using concurrence,say) of initial states with that of genuine entanglement content of the final state generated across the network. Though few examples of such relation are pointed out here, one may try to relate entanglement of arbitrary two-qubit states with that of genuine entanglement content of the resulting $n$-partite state in $\mathcal{P}_{\mathcal{N}}^{(n)}.$

%The parties then perform local measurements on their respective shares and classically communicate their outputs(as per some pre-fixed strategies) for different stages such as security checking, parameter estimation, sifted key generation rounds followed by error reconciliation to obtain the final secret key. 
	\section*{Supplementary Material}
	\subsection{Partial Swap Example With $e$bits}
	Details of the example involving maximally entangled states, Hadamard gate($\mathcal{H}$) and $\mathcal{C}$$-$$NOT$ operations are discussed here. \\
	Each of $\mathcal{S}_1,\mathcal{S}_2$ distributes singlet state:
	\begin{eqnarray}\label{singlet}
		|\psi^{-}\rangle&=&|01\rangle-|10\rangle.
	\end{eqnarray} 
	Overall state vector across the network is given by:
	\begin{eqnarray}
		|\psi\rangle_{1,2,3,4} &=&|\psi^{-}\rangle\otimes |\psi^{-}\rangle
	\end{eqnarray} 
	On the two qubits that it receives from the sources, $A_2$ applies a Hadamard gate followed by $\mathcal{C}$$-$$NOT$ gate with $2^{nd}$ and $3^{rd}$ qubit as control and target qubit respectively. Resulting state vector takes the form:
	\begin{eqnarray}
		|\chi\rangle_{1,2,3,4} &=&\mathcal{C}-NOT(\mathcal{H}(|\psi\rangle_{1,2,3,4}))\nonumber\\
		&=&\frac{1}{2\sqrt{2}}(|0001\rangle-|0010\rangle+|0100\rangle-|0111\rangle\nonumber\\
		&-&|1001\rangle+|1010\rangle+|1100\rangle-|1111\rangle).
	\end{eqnarray}
	$A_2$ next performs Pauli measurement along $X$ axis on $2^{nd}$ qubit of $|\chi\rangle_{1,2,3,4}.$ With equal probability, it obtains output $+$$1$ or $-$$1$ and broadcasts bit value $0$ or $1$ respectively. For bit value $i,$ conditional state vector $|\xi^{(i)}\rangle$ shared in between $A_1,A_2,A_3:$
	\begin{eqnarray}
		|\xi^{(0)}\rangle&=&\frac{1}{2\sqrt{2}}(|000\rangle-|001\rangle+|010\rangle-|011\rangle)\nonumber\\
		&+&|100\rangle+|101\rangle-|110\rangle-|111\rangle.\nonumber\\
		&=&\frac{1}{\sqrt{2}}(|0+-\rangle+|1-+\rangle),\nonumber\\
		|\xi^{(1)}\rangle&=&\frac{1}{2\sqrt{2}}(|000\rangle+|001\rangle-|010\rangle-|011\rangle)\nonumber\\
		&+&|100\rangle-|101\rangle+|110\rangle-|111\rangle.\nonumber\\
		&=&\frac{1}{\sqrt{2}}(|0-+\rangle+|1+-\rangle),\, \textmd{\small{where}}\nonumber\\
		|\pm\rangle&=&\frac{1}{\sqrt{2}}(|0\rangle\pm|1\rangle)\nonumber\\
	\end{eqnarray} 
	Clearly both $|\xi^{(0)}\rangle,|\xi^{(1)}\rangle$ is a GHZ state. Consequently, all the parties share genuine entanglement.
	\subsection{Proof Of Theorem.\ref{thes1}}
Let each of $\mathcal{S}_1,\mathcal{S}_2$ distribute arbitrary pure two-qubit state(Schmidt representation\cite{entg}):
	\begin{eqnarray}\label{pure1}
		\rho_i&=&|\psi(x_i)\rangle\langle \psi(x_i)|\, i=1,2\,\,\textmd{\small{where}}\nonumber\\
		|\psi(x_i)\rangle&=&=\cos(x_i)|01\rangle-\sin(x_i)|10\rangle
	\end{eqnarray} 
The concurrence($\mathcal{C}_i$) of $\rho_i$ is given by:
\begin{eqnarray}\label{conc1}
	\mathcal{C}_i&=&|\sin(2x_i)|,\,\, i=1,2.
\end{eqnarray} 
%Overall state vector across the network is given by:
%	\begin{eqnarray}
%		|\psi\rangle_{1,2,3,4} &=&|\psi^{-}\rangle\otimes |\psi^{-}\rangle
%	\end{eqnarray} 
In $1^{st}$ step of $\mathcal{P}_{\mathcal{N}},$ let $A_2$ apply a Hadamard gate followed by $\mathcal{C}$$-$$NOT$ gate with $2^{nd}$ and $3^{rd}$ qubit as control and target qubit respectively.\\
Resulting $4$-partite state is given by:
	\begin{eqnarray}\label{pure2}
		\rho_{1,2,3,4} &=&|\phi(x_1,x_2)\rangle\langle \phi(x_1,x_2)|,\,\,\textmd{\small{where}}\nonumber\\
		|\phi(x_1,x_2)\rangle&=&\frac{1}{\sqrt{2}}(\cos(x_1)\cos(x_2)(|0001\rangle-|0111\rangle)\nonumber\\
		&-&\cos(x_1)\sin(x_2)(|0010\rangle-|0100\rangle)\nonumber\\
		&-&\cos(x_2)\sin(x_1)(|1001\rangle+|1111\rangle)\nonumber\\
		&+&\sin(x_1)\sin(x_2)(|1010\rangle+|1100\rangle)).
	\end{eqnarray}
In $2^{nd}$ step, let $A_2$ perform Pauli measurement along $X$ axis on $2^{nd}$ qubit of $\rho_{1,2,3,4}.$ With equal probability, it obtains output $+$$1$ or $-$$1.$\\
In $3^{rd}$ step $A_2$ broadcasts bit value $0$ or $1$ on getting $+$$1$ and $-$$1$ respectively. For bit value $i,$ conditional state $\rho^{(i)}$ shared in between $A_1,A_2,A_3$ is given by:
	\begin{eqnarray}\label{pure3}
		\rho^{(i)}&=&\xi^{(i)}\rangle\langle \xi^{(i)}|,\,\, i=1,2,\textmd{\small{with}}\nonumber\\
		|\xi^{(0)}\rangle&=&\frac{1}{\sqrt{2}}(\cos(x_1)\cos(x_2)(|001\rangle+|011\rangle)\nonumber\\
		&-&\cos(x_1)\sin(x_2)(|000\rangle+|010\rangle)\nonumber\\
		&-&	\cos(x_2)\sin(x_1)(|101\rangle-|111\rangle)\nonumber\\
		&-&\sin(x_1)\sin(x_2)(|100\rangle-|110\rangle))\nonumber\\
		|\xi^{(1)}\rangle&=&\frac{1}{\sqrt{2}}(\cos(x_1)\cos(x_2)(|001\rangle+|011\rangle)\nonumber\\
		&+&\cos(x_1)\sin(x_2)(|000\rangle+|010\rangle)\nonumber\\
		&-&\cos(x_2)\sin(x_1)(|111\rangle-|101\rangle)\nonumber\\
		&-&\sin(x_1)\sin(x_2)(|100\rangle-|110\rangle))\nonumber\\
	\end{eqnarray} 
Let the parties adopt the first strategy and compute tangle\cite{kundu} $\tau^{(0)},\tau^{(1)}$ of both $|\xi^{(0)}\rangle,|\xi^{(1)}\rangle.$ It turns out to that both have the same tangle($\tau,$say):
\begin{eqnarray}
	\tau&=&\tau_0=\tau_1=\Pi_{i=1}^2\sin^2(2x_i)\nonumber\\
	&=&(\Pi_{i=1}^2\mathcal{C}_i)^2.
\end{eqnarray}
So irrespective of whether $A_2$ broadcasts $0$ or $1,$ resulting tripartite state is genuinely entangled. So genuine entanglement is generated deterministically in $\mathcal{P}_{\mathcal{N}}.$\\
This completes the proof.$\blacksquare$
	
	\subsection{Svetlichny Inequality}
	$\forall i$$=$$1,\cdots,n,$ let $O_{i,j}$ denote observable corresponding to $j^{th}$ measurement $M_{i,j}$ for $i^{th}$ party.\\
	Svetlichny inequality for $n$$=$$3,4,5$ are used in main text.\\
	Svetlichny inequality for $3$ parties is given by:
	\begin{eqnarray}\label{sv1}
		S_3=|\langle O_{1,0}O_{2,0}O_{3,0}\rangle+\langle O_{1,1}O_{2,0}O_{3,0}\rangle+\langle O_{1,0}O_{2,1}O_{3,0}\rangle&+&\nonumber\\
		\langle O_{1,0}O_{2,0}O_{3,1}\rangle-\langle O_{1,1}O_{2,1}O_{3,0}\rangle-\langle O_{1,1}O_{2,0}O_{3,1}\rangle&-&\nonumber\\
		\langle O_{1,0}O_{2,1}O_{3,1}\rangle-\langle O_{1,1}O_{2,1}O_{3,1}\rangle|\leq4.&&\nonumber\\
	\end{eqnarray}
Tripartite correlations are genuinely nonlocal if Eq.(\ref{sv1}) is violated. $4\sqrt{2}$ is the maximal possible value of the inequality attainable from quantum correlations.
	Svetlichny inequality for $4$ parties is given by:
	\begin{eqnarray}\label{sv2}
S_4=	|	\langle O_{1,0}O_{2,0}O_{3,0}O_{4,0}\rangle+\langle O_{1,1}O_{2,1}O_{3,1}O_{4,1}\rangle&-&\nonumber\\
		\sum_{j_1,j_2,j_3,j_4\in F_1}\langle O_{1,j_1}O_{2,j_2}O_{3,j_3}O_{4,j_4}\rangle&+&\nonumber\\	\sum_{j_1,j_2,j_3,j_4\in F_2}\langle O_{1,j_1}O_{2,j_2}O_{3,j_3}O_{4,j_4}\rangle|\leq8.&&\nonumber\\
	\end{eqnarray}
In Eq.(\ref{sv2}), $F_1$ denotes the set of all possible $4$ bit strings such that in any such string either one or two of the components are $1.$ $F_2$ denotes the set of all possible $4$ bit strings such that in any such string three components are $1.$

Svetlichny inequality for $5$ parties is given by:
\begin{eqnarray}\label{sv3}
S_5=|	\langle O_{1,0}O_{2,0}O_{3,0}O_{4,0}O_{5,0}\rangle-\langle O_{1,1}O_{2,1}O_{3,1}O_{4,1}O_{5,1}\rangle&-&\nonumber\\
	\sum_{j_1,j_2,j_3,j_4\in F_3}\langle O_{1,j_1}O_{2,j_2}O_{3,j_3}O_{4,j_4}\rangle&+&\nonumber\\	\sum_{j_1,j_2,j_3,j_4\in F_4}\langle O_{1,j_1}O_{2,j_2}O_{3,j_3}O_{4,j_4}\rangle|\leq 12.&&\nonumber\\
\end{eqnarray}
In Eq.(\ref{sv3}), $F_3$ denotes the set of all possible $5$ bit strings such that in any such string either one or two or four of the components are $1.$ $F_4$ denotes the set of all possible $5$ bit strings such that in any such string three components are $1.$
\textit{Deriving Form of Svetlichny Inequality For Imperfect Measurements}\\
	In $\mathcal{P}_{\mathcal{N}},$ let each of $\mathcal{S}_1,\mathcal{S}_2$ distribute singlet state(Eq.(\ref{singlet})):
	\begin{eqnarray}
		\rho_{1,2}&=&\rho_{3,4}=|\psi^{-}\rangle\langle \psi^{-}|
	\end{eqnarray} 
	In first step $A_1$ applies the following two-qubit unitary operation on joint state of the qubits that it receives from the sources:
	\begin{eqnarray}
		U&=&\frac{1}{2}(\sigma_0^{\otimes 2}+\sigma_1^{\otimes 2}+\imath(\sigma_2^{\otimes 2}+\sigma_3^{\otimes 2})).
	\end{eqnarray}
	Let $\rho_{1,2,3,4}$ be the overall state after application of $U.$\\
	In second step, $A_1$ tries to apply Pauli measurement along negative $Z$ axis on the $2^{nd}$ qubit of $|\psi^{-}\rangle_{1,2}.$ The measurement settings are unsharp and also suffers from detection loss. So the noisy measurement($M_0(\mu,\nu),$say) is given by Eq.(\ref{imperfect}):
	\begin{eqnarray}\label{imperfect1}
		M_0(\mu,\nu)&=&-\mu\nu\sigma_3+(1-\mu)\sigma_0.
	\end{eqnarray}
For $\mu$$=$$1,$ the Krauss operators for unsharp measurement are:
	\begin{eqnarray}\label{krauss}
		N_+&=&\frac{1}{2\sqrt{2}}\sum_{j=0}^1\sqrt{1+(-1)^j\nu}(\sigma_0-(-1)^j\sigma_3)\nonumber\\
		N_-&=&\frac{1}{2\sqrt{2}}\sum_{j=0}^1\sqrt{1-(-1)^j\nu}(\sigma_0-(-1)^j\sigma_3)\nonumber\\
		\end{eqnarray}
	Now if settings fail to detect events, as said before in main text, let $A_2$ treat 'no-click' event as $+$$1$ outcome instead of discarding it. So in $3^{rd}$ step it broadcasts $o_2$$=$$0$ when it gets $+$$1$ and also when the detector does not click. $\varrho^{(0)}$ is thus given by:
	\begin{eqnarray}\label{cond1}
		\varrho^{(0)}&=&\textmd{Tr}_2[\mu F_++\nonumber\\
		&&(1-\mu)\rho_{1,2,3,4}].\nonumber\\
		F_+	&=&\frac{(\sigma_0\otimes N_+\otimes \sigma_0\otimes\sigma_0)\cdot\rho_{1,2,3,4}\cdot(\sigma_0\otimes N_+\otimes \sigma_0\otimes\sigma_0)^{\dagger} }{\textmd{Tr}[(\sigma_0\otimes N_+\otimes \sigma_0\otimes\sigma_0)\cdot\rho_{1,2,3,4}]}\nonumber\\
	\end{eqnarray}  
	The probability $P_0$ of obtaining $\varrho^{(0)}$ is given by:
	\begin{eqnarray}\label{prob1}
		P_0&=&\mu\textmd{Tr}[(\sigma_0\otimes N_+\otimes \sigma_0\otimes\sigma_0)\cdot\rho_{1,2,3,4}]+(1-\mu)\nonumber\\
		&=&\frac{\mu}{2}+1-\mu=1-\frac{\mu}{2}.
	\end{eqnarray} 
	$A1$ broadcasts $o_2$$=$$1$ when it gets $-$$1.$ $\varrho^{(1)}$ is thus given by:
	\begin{eqnarray}\label{cond2}
	\varrho^{(1)}&=&\textmd{Tr}_2[\mu F_-+\nonumber\\
	&&(1-\mu)\rho_{1,2,3,4}].\nonumber\\
	F_-	&=&\frac{(\sigma_0\otimes N_-\otimes \sigma_0\otimes\sigma_0)\cdot\rho_{1,2,3,4}\cdot(\sigma_0\otimes N_-\otimes \sigma_0\otimes\sigma_0)^{\dagger} }{\textmd{Tr}[(\sigma_0\otimes N_-\otimes \sigma_0\otimes\sigma_0)\cdot\rho_{1,2,3,4}]}\nonumber\\
\end{eqnarray}  
The probability $P_1$ of obtaining $\varrho^{(1)}$ is given by:
\begin{eqnarray}\label{prob2}
	P_0&=&\mu\textmd{Tr}[(\sigma_0\otimes N_-\otimes \sigma_0\otimes\sigma_0)\cdot\rho_{1,2,3,4}]\nonumber\\
	&=&\frac{\mu}{2}.
\end{eqnarray} 
In $4^{th}$ step, let the parties adopt the strategy of verifying whether $	\varrho^{(i)}$ is genuine nonlocal or not by testing Svetlichny inequality. The imperfect versions of two measurements($M_{i,0}(\mu,\nu),M_{i,1}(\mu,\nu),$say) from which $i^{th}$($i$$=$$1,2,3$) party chooses are:
	\begin{eqnarray}\label{imperfect2}
		M_{1,0}(\mu,\nu)&=&\mu\nu\sigma_2+(1-\mu)\sigma_0\nonumber\\
		M_{1,1}(\mu,\nu)&=&\mu\nu\sigma_3+(1-\mu)\sigma_0\nonumber\\
		M_{2,0}(\mu,\nu)&=&\mu\nu(\cos\theta_3,\sin\theta_3,0)\cdot\vec{\sigma}+(1-\mu)\sigma_0\nonumber\\
		M_{2,1}(\mu,\nu)&=&\mu\nu\sigma_3+(1-\mu)\sigma_0\nonumber\\
		M_{3,0}(\mu,\nu)&=&\mu\nu((-\frac{1}{\sqrt{2}},0,\frac{1}{\sqrt{2}})\cdot\vec{\sigma}+(1-\mu)\sigma_0\nonumber\\
		M_{3,1}(\mu,\nu)&=&\mu\nu((\frac{1}{\sqrt{2}},0,\frac{1}{\sqrt{2}})\cdot\vec{\sigma}+(1-\mu)\sigma_0\nonumber\\			
	\end{eqnarray}
	With these measurement settings, correlations arising from $\varrho^{(0)}$ Svetlichny polynomial's expression is given by	$2\sqrt{2}(\nu\mu)^3 (1 $$+$$\nu\mu).$
\subsection{Details Of Examples Using Noisy States }	
	\begin{table}
	\caption{$1^{st}$ column gives the families of states used in $\mathcal{P}_{\mathcal{N}}^{(3)}.$ Next three columns provide details of the operations of central node $A_2$ in first three steps of $\mathcal{P}_{\mathcal{N}}^{(3)}.$ Precisely, $2^{nd},3^{rd}$ and $4^{th}$ column respectively provides information about unitary operation($\mathcal{U}$), single-qubit measurement $M_0$ and labeling of the conditional state shared between all the parties based on the bit value broadcast by $A_2.$ Next column provides the settings used by all the parties in the last step to test Svetlichny inequality(Eq.(\ref{sv1})) violation. Last column gives expression of Svetlichny polynomial(L.H.S. of Eq.(\ref{sv1})) }
	\[
\begin{array}{|c|c|c|c|c|c|}
	\hline
	\rho_{1},\rho_2&\mathcal{U}&M_0&\rho^{(j)}&M_{i,j}&|S_3|\\ 
	&&&&i=1,2,3;&\\
	&&&&j=0,1&\\\hline
	&&\sigma_3&\rho^{(0)}&M_{1,1}=-\sigma_1&4\sqrt{2}v_1v_2\\
	&\frac{1}{\sqrt{2}}(\sigma_0^{\otimes 2}&&&M_{2,1}=-\sigma_2&\\
	\rho(v_1)&&&&M_{3,1}=\frac{-\sigma_2+\sigma_3}{\sqrt{2}}&\\
	\rho(v_2)&+\imath \sigma_2^{\otimes 2})&&&M_{1,2}=\sigma_3&\\
	Eq.(\ref{wer})&&&&M_{2,2}=\sigma_3&\\
	&&&&M_{3,2}=\frac{\sigma_2+\sigma_3}{\sqrt{2}}&\\\cline{4-6}
	&&&\rho^{(1)}&M_{1,1}=\sigma_1&\textmd{\small{same as}}\\
	&&&&M_{2,1}=-\sigma_2&\textmd{\small{above}}\\
	&&&&M_{3,1}=\frac{-\sigma_2+\sigma_3}{\sqrt{2}}&\\
	&&&&M_{1,2}=\sigma_3&\\
	&&&&M_{2,2}=\sigma_3&\\
	&&&&M_{3,2}=\frac{\sigma_2+\sigma_3}{\sqrt{2}}&\\\hline
	&&\sigma_3&\rho^{(0)}&M_{1,1}=\frac{-\sigma_1+\sigma_3}{\sqrt{2}}&\sqrt{2}(1-2p+\\
	&\frac{1}{\sqrt{2}}(\sigma_0^{\otimes 2}&&&M_{2,1}=\frac{\sigma_2+\sigma_3}{\sqrt{2}}&2Y^2X+\\
		\rho_1(\alpha)&&&&M_{3,1}=\frac{\sigma_2+\sigma_3}{\sqrt{2}}&(YX)^2);\\
		\rho_2(\alpha)&+\imath \sigma_2^{\otimes 2})&&&M_{1,2}=\frac{\sigma_1+\sigma_3}{\sqrt{2}}&Y=1-p\\
	Eq.(\ref{grd})&&&&M_{2,2}=\frac{-\sigma_2+\sigma_3}{\sqrt{2}}&X=\sin(2\alpha)\\
	&&&&M_{3,2}=\frac{\sigma_2-\sigma_3}{\sqrt{2}}&\\\cline{4-6}
	&&&\rho^{(1)}&M_{1,1}=\frac{-\sigma_1+\sigma_3}{\sqrt{2}}&\textmd{\small{same as}}\\
	&&&&M_{2,1}=\frac{-\sigma_2-\sigma_3}{\sqrt{2}}&\textmd{\small{above}}\\
	&&&&M_{3,1}=\frac{\sigma_2+\sigma_3}{\sqrt{2}}&\\
	&&&&M_{1,2}=\frac{\sigma_1+\sigma_3}{\sqrt{2}}&\\
	&&&&M_{2,2}=\frac{-\sigma_2+\sigma_3}{\sqrt{2}}&\\
	&&&&M_{3,2}=\frac{-\sigma_2+\sigma_3}{\sqrt{2}}&\\\hline
\end{array}
	\]
\end{table}\label{table:ta1}
Considering th details pertaining to Werner class of states from Table.I, it is clear that for any of the two possible conditional states, Svetlichny inequality violation is observed if:
\begin{eqnarray}
	v_1v_2&&>\frac{1}{\sqrt{2}}\nonumber
\end{eqnarray}
Again concurrence $\mathcal{C}_i$ of $\rho(v_i)$ is given by
\begin{eqnarray}
	\mathcal{C}_i&=&Max[0,\frac{3v_i-1}{2}]\nonumber
\end{eqnarray}
So for entangled Werner states, i.e., $v_i$$>$$\frac{1}{3},$ Svetlichny inequality violation is obtained if:
\begin{eqnarray}
%	\frac{1+2\mathcal{C}_1}{3}\frac{1+2\mathcal{C}_2}{3}&>\frac{1}{\sqrt{2}}\nonumber\\
(1+2\mathcal{C}_1)(1+2\mathcal{C}_2)&>&\frac{9}{\sqrt{2}}\nonumber
\end{eqnarray}
Again, for the noisy entangled states given by Eq.(\ref{grd}), Svetlichny inequality violation is observed if:
\begin{eqnarray}\label{gruds}
	\sqrt{2}(1-2p+2(1-p)^2\sin(2\alpha)&+&\nonumber\\
	(1-p)^2\sin^2(2\alpha))&>&\frac{1}{\sqrt{2}}\nonumber
\end{eqnarray} 
Now, concurrence of both $\rho_1(\alpha),\rho_2(\alpha)$ is given by $\mathcal{C}$$=$$(1-p)\sin(2\alpha).$ So, using $\mathcal{C},$ Eq.(\ref{gruds}) gives:
\begin{eqnarray}
	(1+\mathcal{C})(1+\mathcal{C}-2p)&>&2\sqrt{2}.
\end{eqnarray}
\end{document}